\documentclass[sigconf,nonacm]{acmart}
\usepackage{tikz}
\definecolor{earlyAP}{HTML}{AF480B}
\definecolor{gatedAP}{HTML}{126393}
\acmDOI{}
\acmISBN{}

\title[When Historical Labels Are Still Pending]{When Historical Labels Are Still Pending: Auditing Search-Onset Prediction at Feed Impressions}
\titlenote{Accepted as a short paper at WSDM 2027, Hong Kong, February 15--19, 2027.}

\author{Jiandong Ding}
\orcid{0000-0001-8123-9889}
\affiliation{%
  \institution{Fudan University}
  \city{Shanghai}
  \country{China}}
\email{jdding@fudan.edu.cn}

\begin{document}

\begin{abstract}
Two feed impressions can precede the same search. At the second impression, the first request is already visible, but its final label can reveal the very search we want to predict. We audit this overlap when transferring a search-motivation model from app openings to feed impressions. We hold the observed events fixed and either supply each historical label immediately (\emph{event-time access}) or withhold it until the outcome is known (\emph{resolution-gated access}). On dense Qilin impressions, gating lowers the three-seed mean average precision (AP) of the neural point process NHP-OAM from 0.571 to 0.252, reversing its ranking against a timing baseline (0.302 AP) in every seed. All 8,522 pending positive history slots point to the search that determines the current target. They cover 1,710 positive predictions and 430 distinct searches. At session start, all retained labels have resolved and histogram-based gradient-boosted trees (HGBDT) score 0.153 AP under both rules. Early access still raises AP with six-hour Qilin histories (NHP-OAM, $+0.334$) and a fixed 30-minute KuaiSAR outcome window (HGBDT, $+0.714$). Benchmarks should check that training targets have resolved by each split cutoff and that historical labels were available at prediction time.

\end{abstract}

\ccsdesc[500]{Information systems~Retrieval models and ranking}
\ccsdesc[500]{Information systems~Recommender systems}
\ccsdesc[300]{Information systems~Search interfaces}

\keywords{search-after-recommendation, search onset prediction, label availability, temporal leakage, offline evaluation}

\maketitle

\section{Introduction}
Predicting search onset at feed impressions can inform when to offer
a search shortcut. This timing question complements methods that choose
the intent or query to offer~\citep{fan2019meirec,qi2021queryfeeds,jannach2024intentaware}.
KuaiSAR and Qilin record these transitions~\citep{sun2023kuaisar,chen2025qilin}.
In Qilin, a feed impression is a logged recommendation request.
Moving prediction from app opening to the feed changes both the
prediction unit and the outcome window.

\begin{figure}[!t]
\centering
\begin{tikzpicture}[x=1cm,y=1cm,font=\small]
  \fill[black!4] (4.11,0) rectangle (8.15,-1.54);
  \draw[black!65,semithick,densely dashed] (4.11,0.10)--(4.11,-1.54);
  \draw[->,semithick] (0.06,0)--(8.15,0);
  \foreach \x in {1.32,7.13}{\fill (\x,0) circle (1.65pt);}
  \fill (4.11,0) circle (2.1pt);
  \node[above,align=center] at (1.32,0.14) {Earlier feed request\\$t_j$, 10:00:00};
  \node[above,align=center] at (4.11,0.14) {\textbf{Current prediction}\\$t_i$, 10:00:20};
  \node[above,align=center] at (7.13,0.14) {Future search\\$q_j=q_i$, 10:00:35};

  \draw[black!65,semithick,rounded corners=2pt]
    (1.32,-0.06)--(1.32,-1.21)--(7.13,-1.21)--(7.13,-0.06);
  \draw[black!65,semithick] (4.11,-0.54)--(7.13,-0.54);
  \fill[black!65] (7.13,-0.54) circle (1.05pt);
  \node[fill=black!4,inner xsep=3pt,inner ysep=1pt] at (5.62,-0.54)
    {Current target $y_i=1$};
  \node[fill=white,inner xsep=3pt,inner ysep=1pt] at (2.72,-1.21)
    {Earlier label $y_j=1$};

  \draw[black!25] (0.06,-1.63)--(8.15,-1.63);
  \node[anchor=west,inner sep=0pt] at (0.06,-1.96)
    {\textbf{Historical input at $t_i$}};
  \foreach \y/\accessname in {-2.53/Event-time,-3.16/Resolved}{
    \node[anchor=west,inner sep=0pt] at (0.06,\y) {\accessname};
    \draw[black!45] (4.72,\y)--(5.25,\y);
    \node[draw=black!35,fill=black!3,rounded corners=1.5pt,
          minimum width=2.52cm,minimum height=0.47cm] at (3.49,\y)
      {Earlier event $j$};
  }
  \node[draw=earlyAP,fill=earlyAP!8,semithick,rounded corners=1.5pt,
        minimum width=2.86cm,minimum height=0.47cm] at (6.68,-2.53)
    {Final label $1$};
  \node[draw=gatedAP,fill=gatedAP!6,semithick,dashed,rounded corners=1.5pt,
        minimum width=2.86cm,minimum height=0.47cm] at (6.68,-3.16)
    {Label pending $\bot$};
\end{tikzpicture}
\Description{At 10:00:20, both rules retain the 10:00:00 feed request.
Event-time access already exposes its positive label. Resolution
gating keeps it pending until the search at 10:00:35.}
\caption{One search determines both labels. At the dashed
line ($t_i$), both rules retain event $j$. Only event-time access
reveals its final label before the search.}
\label{fig:timeline}
\end{figure}
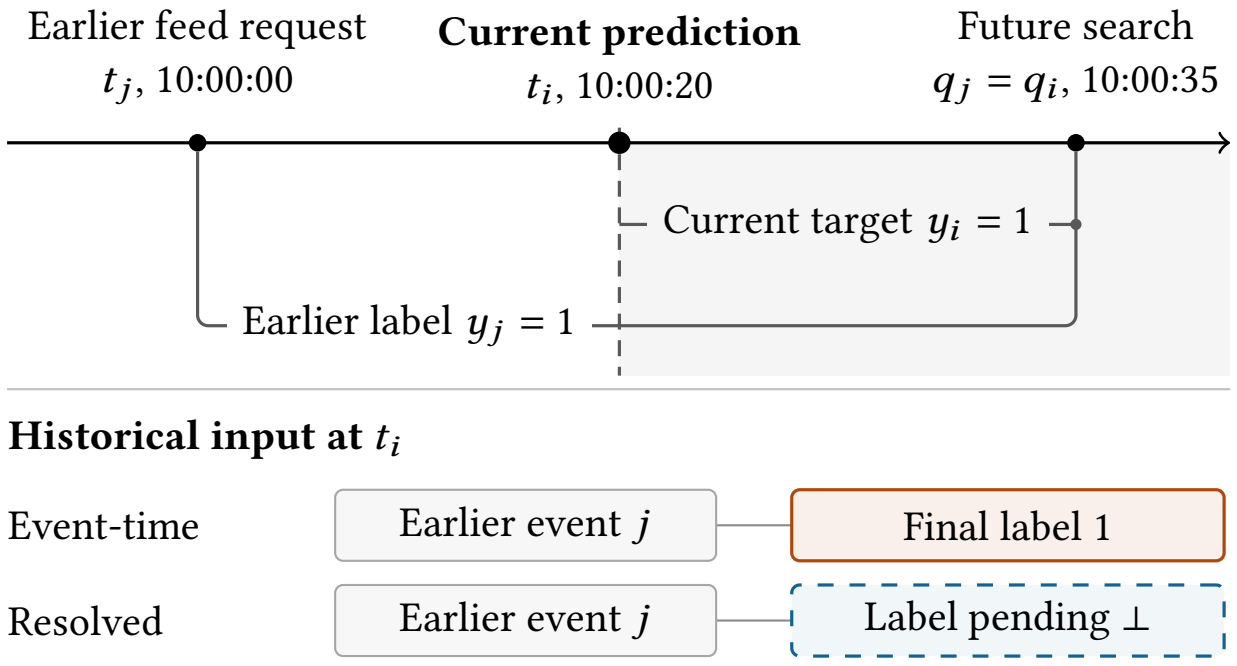

At the second request in Figure~\ref{fig:timeline}, the model
can already observe the first request. Yet the search that will
determine both labels is still 15 seconds away. Supplying the first
label at that moment reveals the current target.

A global chronological split sets a cutoff for fitting~\citep{ji2023dataleakage},
but historical labels must also have resolved by the time of each
prediction. To study how these checks can diverge, we transfer NHP-OAM,
which predicts active search within 30 seconds of app opening~\citep{sun2024nhpoam}.
In its released Open-App Motivation Dataset (OAMD) interface,
the motivation label marks whether an earlier app opening led to
a search. Once known, such marks tell the model which past visits
involved search. At successive feed impressions, however, the
next prediction can arrive before the previous outcome is known.

When can a training label become an input? We keep the same
events in the history and vary only when their labels become
visible. Each predictor learns and is evaluated under the same
access rule. On dense Qilin impressions this choice reverses the
ranking of NHP-OAM and a timing baseline. We trace the shared
searches and test how the gap changes at session start, with
shorter histories and under a fixed outcome window.

\noindent\textbf{Code and results.}
\url{https://github.com/jdding/onsetprediction}

\section{Related Work}
\label{sec:related-work}

Joint search--recommendation models link behavior across
the two services through different interfaces. UniSAR~\citep{shi2024unisar},
UnifiedSSR~\citep{xie2023unifiedssr}, and GenSAR~\citep{shi2025gensar}
connect interaction histories through sequential or generative models,
whereas NHP-OAM predicts app-opening search motivation using prior
sessions and their labels~\citep{sun2024nhpoam}. FocalSwap~\citep{ding2027focalswap}
tests how a recorded search affects the next recommendation by
replacing search inputs while keeping the scorer fixed. We study the
reverse direction by keeping feed requests fixed and varying when
their outcomes become available for search prediction.

Ji et al.~\citep{ji2023dataleakage} show that violations of the global
timeline can alter recommender rankings. Chapelle~\citep{chapelle2014delayed}
models delayed conversion feedback. Badanidiyuru et
al.~\citep{badanidiyuru2021manyconversions} use partial conversion labels
as inputs and explicitly require their availability at inference.
DeltaGate~\citep{ding2026deltagate} studies users returning after
a period of unobserved behavior. Here the request is already
observed, but its outcome is still pending.
We examine label availability within transferred user
histories, measuring its effect on predictor choice and tracing the
future outcomes carried by pending labels. Reproducibility and
observational-feedback studies likewise connect evaluation assumptions
to the interpretation of gains~\citep{ferraridacrema2021troubling,schnabel2016treatments}.

Neural Hawkes models encode event timing and
marks~\citep{mei2017neuralhawkes}, while EasyTPP supports standardized
point-process evaluation~\citep{xue2023easytpp}. We also compare history-only
encoders~\citep{kang2018sasrec,li2020tisasrec,zuo2020thp,zhang2019sahp}
on the same prediction task.
Within the paired NHP-OAM comparison, we keep the architecture fixed
and vary historical-label access.

\section{Prediction-Time Input Contract}
\label{sec:audit-framework}

\subsection{From App Opening to Feed Impressions}
Native NHP-OAM associates each app-opening event with a
30-second motivation target and summarizes prior sessions and their
labels. In Qilin, we make one prediction per logged recommendation
request, even when it returns several items (notes). The target is whether a search follows
in the same reconstructed session. We retain the released history rule---the last
ten eligible events from the same user---and compare two ways of
populating their label slots.

We select the history before checking which labels are available.
This fixes both the events and their pre-anchor content.

\subsection{Outcome Resolution and Two Time Checks}
We group a user's recommendation requests and searches into
sessions, starting a new session after a gap of more than 30 minutes.
For request $i$ at time $t_i$, let $y_i=1$ if a search follows
in that session and $y_i=0$ otherwise. We order a request before
a search at the same timestamp, so the first subsequent search
time $q_i$ can equal $t_i$. Let $u_i$ be the session's last
event time. The label resolves at
\begin{equation}
r_i=
\begin{cases}
q_i, & y_i=1,\\
u_i+30\text{ minutes}, & y_i=0 .
\end{cases}
\label{eq:resolution}
\end{equation}
Let $J_i$ be the ordered list of up to ten most recent eligible
same-user rows with $t_j<t_i$, selected before checking label availability.
For each fixed slot $j\in J_i$, event-time access supplies
$\ell_{ij}^{\mathrm{event}}=y_j$, while resolution-gated access supplies
\begin{equation}
\ell_{ij}^{\mathrm{res}}=
\begin{cases}
y_j, & r_j\leq t_i,\\
\bot, & r_j>t_i,
\end{cases}
\qquad j\in J_i.
\label{eq:strict-observable}
\end{equation}
We treat a label as available at $r_j=t_i$. A search tied
with the current request can thus reveal an earlier label even
though target construction orders the request first. We quantify
this ambiguity in Section~\ref{sec:trace}. A pending label $\bot$
is distinct from a resolved negative and from padding.

\textbf{Target maturity} requires each training or validation target
to resolve by its split cutoff $c$ ($r_i\leq c$).
\textbf{Prediction-time label resolution} requires each historical
label supplied to example $i$ to have resolved by $t_i$ ($r_j\leq t_i$).
An example's target can mature by the cutoff even
though its historical labels were still pending when the prediction
was made.

During test replay, model weights stay fixed as labels resolve.
Fully resolved histories give identical inputs, although separately
fitted models may still differ.

Two impressions $j$ and $i$ in the same session with no search
between their anchor positions share the remaining search events.
Their labels agree ($y_j=y_i$), and if positive, they refer to the
same first search ($q_j=q_i$). If $q_i>t_i$, supplying the earlier
positive label reveals the current target before the shared search
occurs. We call this channel \emph{shared-outcome leakage}.

\subsection{A Matched Comparison That Retains Events}
NHP-OAM uses a zero label embedding for pending outcomes and
a separate embedding for resolved negatives. Attention retains
pending events and masks padding. Both variants use up to ten
earlier slots and a label-free current slot. We match seeds,
populations, hyperparameters and validation selection. Both variants use the same auxiliary loss for event timing and
marks. Only resolved labels contribute to its log-likelihood, and
an interval contributes to the integral only if both adjacent
endpoints have resolved.

We apply each rule throughout training, validation and testing.
The contrast therefore includes adaptation to the available inputs.

\section{Experiments and Findings}
\label{sec:attribution}

\subsection{Experimental Setup}

\textbf{Populations.} We split Qilin at the global 60th and 70th
percentiles of request time. For the dense comparison, we populate both the recommendation
and search histories of NHP-OAM by requiring a prior recommendation
click and a prior query or search-result click for both anchors and history rows. This retains 13,934 of 28,363 test anchors
(49.1\%). The mature training and validation sets contain 6,385
and 1,773 anchors, with 444 and 379 positives. At session start
we first restrict both anchors and history rows to the first
recommendation request in each session, then apply eligibility.

For KuaiSAR we use the KuaiSAR-small release~\citep{sun2023kuaisar}.
Each distinct user--recommendation timestamp starts a 30-minute
window. A label resolves at the first search or, for negatives, at
the deadline. We exclude search-tied anchors and require the window
to end by the earlier of the last timestamps in the two streams. Global 60\%/70\%
cutoffs yield 966,240 mature training and 155,929 validation targets.

\begin{table}[!htbp]
\centering
\small
\setlength{\tabcolsep}{2pt}
\caption{Test populations. Both input rules share anchors within
each row. Rows differ in population. KuaiSAR also changes the
outcome window.}
\label{tab:populations}
\begin{tabular*}{\columnwidth}{@{\extracolsep{\fill}}lrrr@{}}
\toprule
Population & Anchors & Positives (\%) & Users\\
\midrule
Qilin dense & 13,934 & 2,832 (20.3\%) & 3,070\\
Qilin session start & 4,824 & 627 (13.0\%) & 2,685\\
Qilin six-hour & 10,335 & 2,345 (22.7\%) & 2,263\\
KuaiSAR 30 min & 487,065 & 24,136 (5.0\%) & 15,527\\
\bottomrule
\end{tabular*}
\end{table}

\textbf{Predictors.} The Qilin timing baseline uses histogram-based
gradient-boosted trees (HGBDT) with 37 features. These summarize
gaps, age, span and density in recommendation, search-result-click,
query and pooled histories, plus the last channel and calendar time.
HGBDT and logistic regression each add two indicators per label
slot, one per class. Both are zero for a withheld label.
Logistic regression uses balanced class weights and standardizes
timing features on the training set. KuaiSAR uses 27 timing and
availability features and ten scalar label slots ($-1$ for pending,
missing for padding). HGBDT uses unscaled inputs, 180 iterations,
at most 15 leaves, learning rate 0.04 and L2 penalty 0.08. The
KuaiSAR sensitivity setting uses 150 iterations, rate 0.07 and
penalty 0.1. Both use fixed tree counts.

Neural models use three seeds, at most 30 epochs and patience five,
restoring the checkpoint with highest validation AP. NHP-OAM uses
Adam at $10^{-4}$, batches of 64 and 32-dimensional item, time and
user embeddings.

\textbf{Metrics and uncertainty.} We compare average precision (AP)
on identical test anchors within each contrast and use ROC-AUC to check
the dense-Qilin ordering. Let $\mathbf y$ be their target vector and
$\mathbf s_k^a$ the score vector from neural fit $k$ under input rule
$a\in\{\mathrm{event},\mathrm{res}\}$. For $K=3$ seeds,
\begin{equation}
\Delta\mathrm{AP}=\frac{1}{K}\sum_{k=1}^{K}
\left[\mathrm{AP}(\mathbf y,\mathbf s_k^{\mathrm{event}})
-\mathrm{AP}(\mathbf y,\mathbf s_k^{\mathrm{res}})\right].
\label{eq:paired-ap}
\end{equation}
We resample users with replacement 2,000 times, keeping all their
anchors together. Each draw applies to both rules and all seeds
in Equation~\ref{eq:paired-ap}. The 95\% percentile intervals
condition on the fitted models. We report seed variation separately
and compare AP within populations.

\subsection{Label Access Reverses the Ranking}

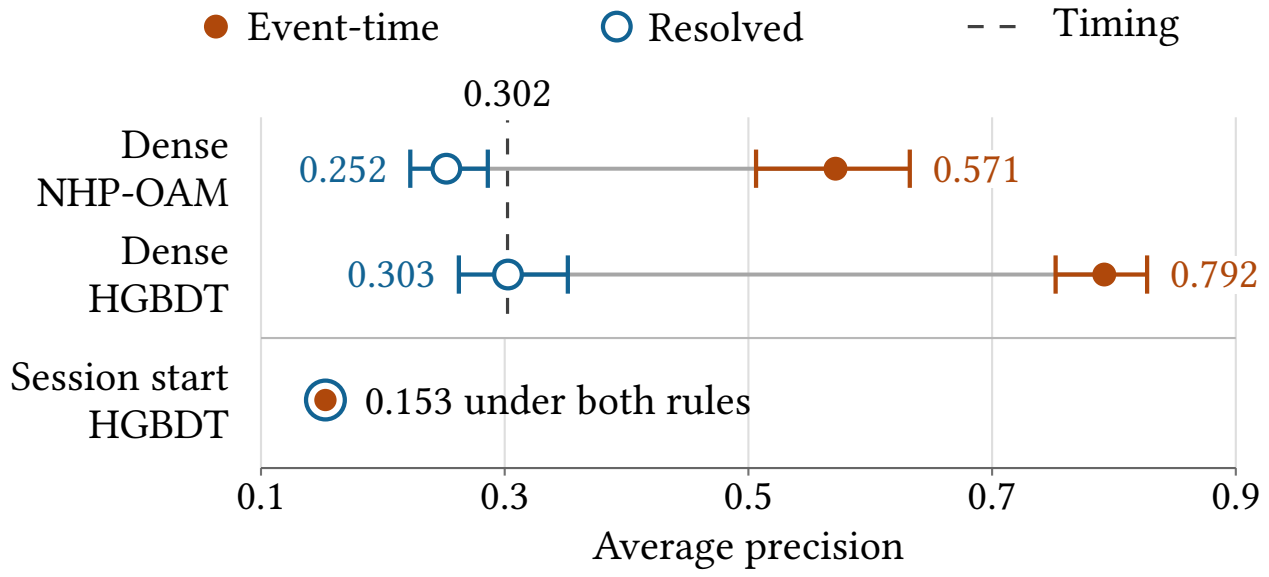
\begin{figure}[!t]
\centering
\begin{tikzpicture}[x=8.06cm,y=1cm,font=\fontsize{8}{9}\selectfont,inner sep=1pt]
  \fill[earlyAP] (.063,2.92) circle (2.25pt);
  \node[right] at (.084,2.92) {Event-time};
  \draw[gatedAP,thick,fill=white] (.392,2.92) circle (2.6pt);
  \node[right] at (.413,2.92) {Resolved};
  \draw[black!75,dashed,semithick] (.68,2.92)--(.73,2.92);
  \node[right] at (.745,2.92) {Timing};

  \foreach \x in {0.1,0.5,0.7,0.9}{
    \draw[black!13] (\x,0)--(\x,2.32);
  }
  \draw[black!13] (.3,0)--(.3,.86);
  \foreach \x in {0.1,0.3,0.5,0.7,0.9}{
    \draw[black!55] (\x,0)--(\x,-.05);
    \node[below] at (\x,-.055) {\x};
  }
  \draw[black!60] (.1,0)--(.9,0);
  \node at (.50,-.54) {Average precision};
  \draw[black!75,dashed,semithick] (.302315,1.02)--(.302315,2.30);
  \node at (.302315,2.48) {0.302};
  \node[left,align=right] at (.079,1.98) {Dense\\NHP-OAM};
  \node[left,align=right] at (.079,1.28) {Dense\\HGBDT};
  \node[left,align=right] at (.079,.45) {Session start\\HGBDT};
  \draw[black!28] (.1,.86)--(.9,.86);

  \foreach \y/\a/\b/\c/\d/\e/\f/\g/\h in {
    1.98/.252125/.220783/.287885/.571485/.504525/.634189/0.252/0.571,
    1.28/.302702/.260633/.353561/.792055/.750372/.828951/0.303/0.792}{
    \draw[black!35,line width=.75pt] (\a,\y)--(\d,\y);
    \draw[gatedAP,thick,|-|] (\b,\y)--(\c,\y);
    \draw[earlyAP,thick,|-|] (\e,\y)--(\f,\y);
    \draw[gatedAP,thick,fill=white] (\a,\y) circle (2.6pt);
    \fill[earlyAP] (\d,\y) circle (2.25pt);
    \node[left,fill=white,text=gatedAP] at (\b-.012,\y) {\g};
    \node[right,fill=white,text=earlyAP] at (\f+.012,\y) {\h};
  }
  \draw[gatedAP,thick,fill=white] (.152873,.45) circle (3.65pt);
  \fill[earlyAP] (.152873,.45) circle (2.1pt);
  \node[right] at (.18,.45) {0.153 under both rules};
\end{tikzpicture}
\Description{Event-time and resolved-label AP on dense Qilin and session-start anchors. On dense Qilin, NHP-OAM falls from 0.571 to 0.252 across the 0.302 timing reference. HGBDT falls from 0.792 to 0.303. At session starts its two points coincide at 0.153.}
\caption{Label availability on Qilin. Each pair shares its
observed histories. Dense-row bars show 95\% user-bootstrap intervals
for AP. Table~\ref{tab:short-results} gives paired gap intervals.
The timing reference applies only to dense anchors.
NHP-OAM averages three validation-selected fits.}
\label{fig:availability}
\end{figure}

Resolution gating reverses the dense-Qilin model comparison
(Table~\ref{tab:short-results} and Figure~\ref{fig:availability}).
NHP-OAM scores 0.571 AP with event-time labels (seed SD 0.043),
above the timing baseline at 0.302, but withholding unresolved labels in
fitting and evaluation lowers its AP to 0.252 (SD 0.005).
The event-time minus resolved gap is $+0.319$ [0.268, 0.363], and
the ordering reverses in every seed. Gated NHP-OAM trails timing
by 0.050 AP on average (difference interval $[-0.080, -0.022]$).
ROC-AUC also places timing (0.635) between event-time (0.778)
and gated NHP-OAM (0.551).
\begin{table}[!htbp]
\centering
\small
\setlength{\tabcolsep}{2pt}
\caption{Paired AP within each population (Table~\ref{tab:populations}).
$\Delta\mathrm{AP}$ is event-time minus resolved AP before rounding. The 95\% paired user-bootstrap
intervals condition on fitted models. NHP-OAM rows average three fits
and use HGBDT for timing. Tabular rows use their own timing-only fits.}
\label{tab:short-results}
\begin{tabular*}{\columnwidth}{@{\extracolsep{\fill}}lrrrr@{}}
\toprule
Predictor & Event-time & Resolved & Timing & $\Delta\mathrm{AP}$ [95\% CI]\\
\midrule
\multicolumn{5}{@{}l}{\emph{Qilin dense}}\\
\hspace{0.6em}NHP-OAM & 0.571 & 0.252 & 0.302 & $+0.319$ [0.268, 0.363]\\
\hspace{0.6em}HGBDT   & 0.792 & 0.303 & 0.302 & $+0.489$ [0.454, 0.517]\\
\hspace{0.6em}Logistic reg. & 0.628 & 0.291 & 0.292 & $+0.336$ [0.300, 0.364]\\
\addlinespace[3pt]
\multicolumn{5}{@{}l}{\emph{Qilin session start}}\\
\hspace{0.6em}HGBDT   & 0.153 & 0.153 & 0.147 & $\phantom{+}0.000$ [0.000, 0.000]\\
\addlinespace[3pt]
\multicolumn{5}{@{}l}{\emph{Qilin six-hour}}\\
\hspace{0.6em}NHP-OAM & 0.602 & 0.269 & 0.336 & $+0.334$ [0.294, 0.367]\\
\addlinespace[3pt]
\multicolumn{5}{@{}l}{\emph{KuaiSAR 30 min}}\\
\hspace{0.6em}HGBDT   & 0.889 & 0.176 & 0.175 & $+0.714$ [0.683, 0.737]\\
\bottomrule
\end{tabular*}
\end{table}

Early access raises AP by 0.489 for HGBDT and 0.336 for
logistic regression. HGBDT's AUC reaches 0.910 with event-time
labels, 0.634 with resolved labels and 0.635 with timing alone.
Adding resolved labels to timing changes HGBDT AP by $+0.0004$
([$-0.012$, 0.012]) and logistic regression AP by $-0.001$
([$-0.004$, 0.002]), computed before rounding the scores in
Table~\ref{tab:short-results}. One reason for these small changes may be
that the search resolving a positive label can already appear
in the query-timing features.

On the same anchors, history-only SASRec~\citep{kang2018sasrec},
TiSASRec~\citep{li2020tisasrec}, THP~\citep{zuo2020thp}, and
SAHP~\citep{zhang2019sahp} achieve 0.221--0.244 AP, compared with
0.252 for resolution-gated NHP-OAM
(Table~\ref{tab:same-endpoint-diagnostics}).
These references use observed histories without target-derived
prior labels.
\begin{table}[!htbp]
\centering
\small
\setlength{\tabcolsep}{1.0pt}
\caption{History-only encoders on dense Qilin. AP and AUC
average three fits. AP intervals condition on these fits.
SD measures variation in AP across seeds.}
\label{tab:same-endpoint-diagnostics}
\begin{tabular*}{\columnwidth}{@{\extracolsep{\fill}}lrrr@{}}
\toprule
Encoder & AP [95\% CI] & SD & AUC \\
\midrule
SASRec & 0.244 [0.202, 0.294] & 0.007 & 0.562 \\
TiSASRec & 0.221 [0.201, 0.245] & 0.003 & 0.518 \\
THP & 0.233 [0.209, 0.260] & 0.003 & 0.533 \\
SAHP & 0.232 [0.209, 0.258] & 0.009 & 0.535 \\
\bottomrule
\end{tabular*}
\end{table}

\subsection{Which Predictions Share a Search?}
\label{sec:trace}
Of 81,625 dense Qilin test slots, 35,200 are pending across 7,619 of 13,934 anchors (54.7\%). All 8,522 pending positive slots share the
current target's first future search. Counting each search once
by its position in the user's session gives 430 searches across
1,710 of 2,832 positive anchors (60.4\%). Early access also
reveals negatives before session closure. Changing access to both
classes together prevents attributing the gap to either alone.

Table~\ref{tab:pending} groups test anchors by the number of
pending slots of either sign. We compute AP within each group
using the same fitted models throughout. For the 6,315 anchors
with no pending labels, the two rules give identical test inputs.
The small AP difference ($-0.006$) reflects separate fits.
For the 2,120 anchors with one pending slot, NHP-OAM scores
0.619 with event-time access and 0.265 with resolved access.
The gap grows from 0.353 in this group to 0.737 when all ten slots
are pending. The trend shows where the fitted models diverge.
Browsing history and positive rates vary across groups, so estimating the
AP effect of one additional slot would require a controlled comparison.
\begin{table}[t]
\centering
\small
\caption{Dense Qilin test anchors by number of pending slots.
AP averages three NHP-OAM fits within each group. Differences
use unrounded AP. The event-time AP in the last row is 0.9997.}
\label{tab:pending}
\begin{tabular*}{\columnwidth}{@{\extracolsep{\fill}}lrrrrr@{}}
\toprule
Pending & Anchors & Positives & Event-time & Resolved & $\Delta\mathrm{AP}$ \\
\midrule
0 & 6,315 & 1,122 & 0.245 & 0.251 & $-0.006$ \\
\addlinespace[2pt]
1 & 2,120 & 421 & 0.619 & 0.265 & $+0.353$ \\
2--4 & 2,379 & 516 & 0.754 & 0.277 & $+0.477$ \\
5--9 & 1,380 & 316 & 0.884 & 0.249 & $+0.635$ \\
10 & 1,740 & 457 & 1.000 & 0.263 & $+0.737$ \\
\bottomrule
\end{tabular*}
\end{table}

\textbf{Timestamps and follow-up.} One request in each split
shares a millisecond with a search. These searches resolve three
history slots in training, none in validation and four in test. Removing
the single tied positive test anchor preserves the reversal in
every seed. On the full test set, even ranking that anchor first
with all other scores fixed gives at most 0.259 gated AP across
seeds, below timing at 0.302. This bound applies only to test-time
rescoring. We retain negatives whose
inactivity deadline exceeds the last log event and flag them as
potentially censored. Both flagged requests fall outside the
dense and six-hour cohorts.

\textbf{Session start.} All 9,260 retained test slots come from
completed sessions. The two access rules yield identical label
matrices during fitting and evaluation. Fitting HGBDT separately
under each rule gives identical scores and 0.153 AP.

\subsection{Shorter Histories and Fixed Windows}
To test whether the gap depends on accumulating a long history,
we require six hours of observation and restrict the history to
those six hours. Among 10,335 Qilin anchors, NHP-OAM's paired
gap is $+0.334$ [0.294, 0.367] (Table~\ref{tab:short-results}).
To check variation over time, we also group dense test anchors
by request-time decile of the full log. Across the last three
deciles, gaps range from 0.295 to 0.367 and all paired intervals
lie above zero.

On KuaiSAR, we use HGBDT to test whether the gap persists
with a fixed 30-minute outcome window.
A negative label resolves at the deadline even if browsing continues.
HGBDT scores 0.889 with event-time labels, 0.176 with resolved
labels, and 0.175 with timing alone. The paired gap is
$+0.714$ [0.683, 0.737]. The resolved-minus-timing increment is
$+0.0004$ AP, with a 95\% paired interval of $[-0.0050, 0.0081]$. Across the
full population and a fixed one-in-32 user subsample, both predefined
tree settings retain an event-time minus resolved gap of 0.714--0.750.

\section{Implications and Conclusion}
\label{sec:discussion}

On dense Qilin, AP and AUC agree on which model to select
under each rule. Both favor NHP-OAM with early label access
and the timing baseline with resolution gating. The choice changes even though both evaluations
retain the same requests. KuaiSAR extends the evidence for score
inflation to a fixed window with HGBDT.

\textbf{Which requests are exposed?} We first look back up to ten
requests per user, regardless of eligibility. Pending labels occur
at 45.6\% of excluded anchors (6,577 of 14,429) and 54.8\% of
dense anchors (7,640 of 13,934). The dense cohort also has a higher search
rate (20.3\% vs.\ 6.2\%). Under the model's history rule, pending
slots occur at 54.7\% of dense anchors and zero excluded anchors.
At an excluded request the user has yet to meet the activity
requirements, so none of their earlier requests qualifies either.
The ranking comparison thus describes an active subset with
more opportunities for overlapping outcomes.

\textbf{A check for benchmark builders.} Record both the request
time and the time its outcome becomes known. Select the history
first, then mask pending labels. Filtering by resolution first
can silently replace recent requests with older ones. To test
the implementation, follow a request across two predictions that
straddle its first search. Its label should change from pending
to positive while the request stays in the history. Use event
order to break ties, or wait one clock tick if order is unavailable.

The released NHP-OAM interface illustrates why this check matters.
An earlier app opening's motivation may already be known by the next
session. Overlapping feed requests can invalidate that assumption.
Our audit establishes the risk in this transfer. Measuring its
frequency in deployed systems would require inspecting their
feature logs. To test whether the change in model choice benefits
users, a trial could randomize users between search-shortcut
policies at matched prompt rates and compare successful searches
and dismissals.

\textbf{A chronological split answers only one timing question.}
A training target may have resolved by the cutoff even though a
historical label was still pending when the prediction was made. Checking
both times lets an offline comparison preserve what the user
did without giving the model advance knowledge of the outcome.

\section*{Ethical Considerations}

We use released research logs under their access terms. The study
evaluates offline predictions and introduces no intervention on users.
The shared artifact excludes raw queries and user-level records.
A future search-shortcut policy would require separate assessment of
privacy, user control, and behavioral effects.

\raggedbottom
\interlinepenalty=10000
\AddToHookNext{shipout/after}{\balance}
\bibliographystyle{ACM-Reference-Format}
\bibliography{references}

\end{document}